\documentclass[sigconf,nonacm]{acmart}
\AtBeginDocument{%
  }

\setcopyright{none}
\copyrightyear{2027}
\acmYear{2027}
\acmDOI{XXXXXXX.XXXXXXX}
\acmConference[CHI '27]{CHI Conference on Human Factors in Computing
  Systems}{2027}{TBA}
\acmISBN{978-1-4503-XXXX-X/2027/05}

\usepackage{stfloats}
\begin{document}

\title{GlyphFix: A Mixed-Initiative Workflow for Localized Text Repair in AI-Generated Videos}

\author{Xiangze Meng}
\email{xmeng560@connect.hkust-gz.edu.cn}
\affiliation{%
  \department{Computational Media and Arts}
  \institution{The Hong Kong University of Science and Technology (Guangzhou)}
  \city{Guangzhou}
  \country{China}
}

\author{Zheng Wei}
\email{zwei302@connect.hkust-gz.edu.cn}
\affiliation{%
  \institution{Korea Advanced Institute of Science and Technology}
  \city{Daejeon}
  \country{Republic of Korea}
}

\author{Zhe Yan}
\email{zyan698@connect.hkust-gz.edu.cn}
\affiliation{%
  \institution{The Hong Kong University of Science and Technology (Guangzhou)}
  \city{Guangzhou}
  \country{China}
}

\author{Anyi Rao}
\email{anyirao@ust.hk}
\affiliation{%
  \department{Arts and Machine Creativity}
  \institution{The Hong Kong University of Science and Technology}
  \city{Hong Kong}
  \country{China}
}

\author{Pan Hui}
\email{panhui@ust.hk}
\affiliation{%
  \department{Computational Media and Arts}
  \institution{The Hong Kong University of Science and Technology}
  \city{Hong Kong}
  \country{China}
}

\renewcommand{\shortauthors}{Meng et al.}

\begin{abstract}
AI-generated videos can have illegible or temporally unstable text when the scene remains usable. We present \textit{GlyphFix}, a mixed-initiative workflow for localized text repair that separates semantic content, spatial behavior, and visual appearance. GlyphFix associates text regions across frames, generates revisable semantic proposals, stabilizes estimated trajectories, and supports bounded appearance editing. A formative study with five video creators informed the workflow; an offline technical characterization examined semantic proposal ranking and spatial processing; and a within-subject study with 16 participants evaluated execution of creator-known repairs. GlyphFix required 27.2\% of the mean completion time of participant-selected conventional workflows. An assessment by five raters found high semantic correctness ($M=6.00$, $SD=0.71$), repair quality of $M=4.60$ ($SD=1.14$), and 80\% practical-use acceptability, while visual integration remained limited. Interviews showed automation reduced repetitive frame-level work while redistributing creator control across repair layers. We articulate \textit{aesthetic decoupling} as selectively preserving evidence from generated artifacts while re-authoring unstable properties.
\end{abstract}

\begin{teaserfigure}
  \centering
  \includegraphics[width=\textwidth]{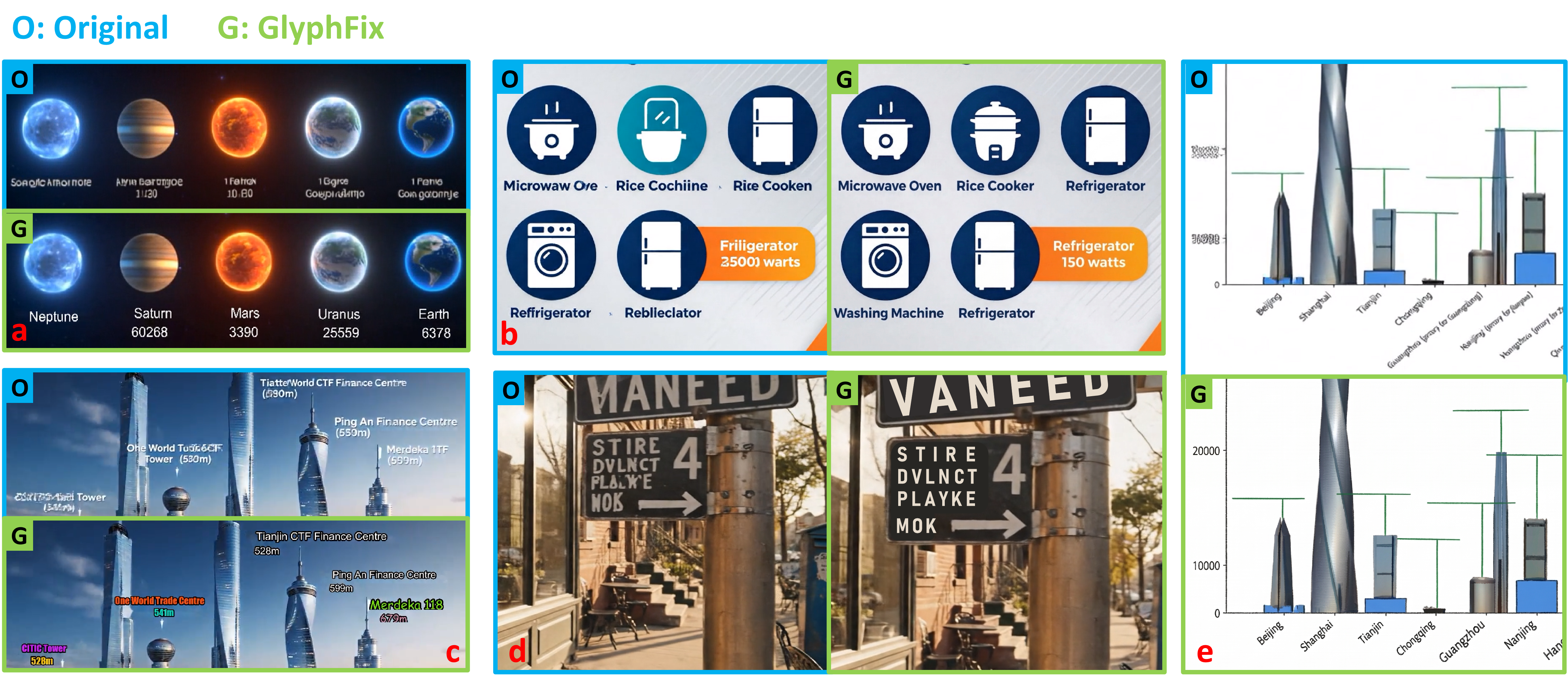}
   \caption{ Overview of localized text repair with \textit{GlyphFix}. Original AI-generated videos (O) contain corrupted or temporally unstable textual elements, while the corresponding \textit{GlyphFix} outputs (G) show creator-confirmed replacements rendered along stabilized trajectories. Examples include (a) planetary-radius labels, (b) appliance power labels, (c) building-ranking annotations, (d) street-sign text, and (e) housing-price visualization.}
  \Description{A grid of 5 image pairs labeled a through e. Each pair compares the 'Original' AI-generated video frame, which contains disorganized text, with the 'GlyphFix' frame, where the text is clearly legible and neatly integrated into the scene.}
  \label{fig:teaser}
\end{teaserfigure}

\maketitle

\section{Introduction}

Generative AI has made it increasingly easy to create visually rich videos from natural-language prompts. Creators can now synthesize scenes, motion, and visual styles that would previously require substantial production effort
\cite{blattmann2023stable, singer2023make, wei2025cinevision, xing2025make}.
Yet generated videos are rarely satisfactory in every detail. Among the most conspicuous failures are corrupted textual elements: characters may morph across frames, disappear, flicker, or become visually incoherent even when the surrounding scene remains usable. These localized failures create a distinct post-generation problem. Rather than regenerate an otherwise satisfactory clip, creators may want to preserve what already works while selectively repairing only the textual elements that no longer communicate the intended content.

Existing repair practices offer imperfect alternatives. Conventional visual-effects tools such as \textit{Adobe After Effects} (AE) provide fine-grained control, but repairing even a small text region can require repeated masking, tracking, keyframe adjustment, repositioning, compositing, and styling across frames. Generative alternatives, including video inpainting and prompt-based revision
\cite{zhou2023propainter, wu2023tune, liu2024generative},
can reduce some of this low-level manipulation but typically provide less explicit control over the scope and intermediate states of a local repair. This exposes a broader interaction tension: manual reconstruction preserves local control at the cost of substantial operational work, whereas generative revision reduces manual operations while making it harder to inspect or selectively correct how the repair is produced.

Text makes this tension particularly visible because repairing a corrupted textual element is not a single reconstruction problem. A creator may need to determine \textit{what the text should say}, \textit{how it should remain anchored to the scene over time}, and \textit{how the repaired element should appear}. These decisions may rely on different forms of evidence and may fail independently. A corrupted region can still provide useful information about approximate position and scene motion while offering unreliable evidence about character shape or temporal stability. Conversely, contextual information may suggest a plausible textual interpretation even when the rendered glyphs are severely distorted. Treating the source artifact as a single target for faithful reconstruction can therefore preserve precisely the properties that motivated the repair.

This observation raises an interaction-design question beyond improving recognition, tracking, or rendering accuracy: \textit{where should automation operate, and where should creator judgment remain necessary?} Localized repair contains both repetitive operations that are costly to perform frame by frame and decisions whose errors can change the meaning, placement, or visual interpretation of the repaired artifact. A useful repair workflow must therefore do more than automate difficult operations; it must also determine how computational assistance can reduce repetitive work while preserving appropriate opportunities for inspection and correction~\cite{heer2019agency}.

To understand how these tensions arise in practice, we conducted a formative study with five video creators who repaired corrupted text using conventional and generative workflows. Their experiences revealed four recurring breakdowns. First, specifying the desired text did not guarantee that a generative revision would preserve it, leaving semantic correctness as a decision that still required inspection. Second, following corrupted spatial observations too literally could reproduce unwanted jitter and deformation, suggesting that the visible artifact was useful evidence for scene anchoring but not necessarily ground truth for the repaired trajectory. Third, existing workflows fragmented localized repair across repeated frame-level manipulation or repeated cycles of generation and inspection. Finally, even a semantically correct and spatially stable replacement could remain visually disconnected from the surrounding scene, making visual integration an additional authoring decision rather than a by-product of semantic correction. Together, these findings motivated a workflow that separates semantic commitment, spatial anchoring, and visual appearance while reducing repetitive cross-frame work.

Based on these findings, we developed \textbf{\textit{GlyphFix}}, a mixed-initiative system for localized text repair in AI-generated videos. GlyphFix treats repair as a sequence of related but separable decisions about semantic content, spatial behavior, and visual appearance. The system associates textual regions across frames, aggregates textual and contextual evidence into candidate semantic proposals, estimates and stabilizes their trajectories, and provides localized controls for confirming textual content and revising replacement appearance before rendering. Semantic interpretations remain explicitly revisable, while spatial processing is more strongly automated and appearance remains adjustable through bounded creator-facing controls. In this way, GlyphFix shifts creator effort away from repeated frame-level manipulation and toward semantic confirmation and visual adjustment.

We evaluate \textit{GlyphFix} through three complementary empirical components that address different parts of the workflow. An offline technical characterization examines whether semantic proposal ranking, cross-frame association, and trajectory stabilization produce sufficiently reliable intermediate outputs for mixed-initiative repair. We then conducted a within-subject user study with 16 participants comparing \textit{GlyphFix} with participant-selected conventional workflows using Adobe After Effects or CapCut. Because the intended replacement text was provided in both conditions, the user study evaluates execution of a creator-known repair rather than independent semantic recovery; it therefore primarily examines the interactional value of workflow decomposition, automated spatial handling, revisable semantic commitment, and bounded appearance editing. Participants completed the studied repairs substantially faster with \textit{GlyphFix}, requiring approximately 27.2\% of the mean completion time of the conventional workflows. Finally, five independent raters evaluated the resulting repair quality without being informed of the workflow used to produce the evaluated material. Their ratings showed high semantic correctness, generally positive temporal stability and overall repair quality, and 80\% practical-use acceptability, while visual integration remained the weakest-rated dimension. Interviews further indicated that automation reduced repetitive frame-level work while redistributing creator control across repair layers.

Our work makes three contributions:

\begin{itemize}
    \item \textbf{An empirical characterization of localized text repair in AI-generated video}, identifying recurring breakdowns around semantic commitment, scene anchoring, repetitive cross-frame operations, and visual integration across conventional and generative workflows.

    \item \textbf{A mixed-initiative design approach for post-generation repair} that treats semantic, spatial, and appearance-related decisions as distinct points of intervention and explores a property-specific allocation of automation and creator judgment.

    \item \textit{GlyphFix} and a complementary empirical evaluation of its repair workflow, combining technical characterization of semantic proposals, cross-frame association, and trajectory stabilization; a within-subject study of creator-known repairs examining workflow efficiency, mixed-initiative control, and bounded visual re-authoring; and an independent assessment of the resulting repair quality.
\end{itemize}

\section{Related Work}

Our work relates to three areas: visual-text generation and post-generation repair, interactive control in generative media authoring, and mixed-initiative human--AI interaction. We review how prior work has approached textual fidelity, localized visual revision, and the distribution of control between users and computational systems. Together, these areas motivate our focus on localized repair of generated video, where semantic, spatial, and visual properties may require different forms of computational support and creator intervention.

\subsection{Visual Text Generation and Post-generation Repair}

Generating legible and semantically correct text remains challenging for image- and video-generation models because textual elements must satisfy both linguistic and visual constraints. Recent work has improved visual-text fidelity through glyph-aware conditioning, representation alignment, planning, and localized refinement~\cite{yang2023glyphcontrol,chen2023textdiffuser}. AnyText~\cite{tu2024anytext}, DesignDiffusion~\cite{designdiffusion2025}, and TextIT~\cite{textit2024}, for example, improve the structure and legibility of generated text, while VideoRepair~\cite{videorepair2024} and SceneVTG~\cite{scenevtg2024} address textual consistency through localized refinement or additional planning. These approaches primarily seek to improve text during generation or through automated correction.

Post-generation methods instead modify content after an image or video has already been produced~\cite{roy2020stefann,ji2024diffste,kasten2021layered}. Video inpainting approaches such as ProPainter~\cite{zhou2023propainter} reconstruct selected regions using surrounding spatial and temporal evidence, while prompt-guided and video-to-video approaches~\cite{liu2024generative,wu2023tune} enable higher-level transformations of existing content. Interactive segmentation and rotoscoping also combine automation with user correction~\cite{li2005videocutpaste,li2016rotopp}. Conventional editing tools such as \textit{Adobe After Effects} provide an alternative based on explicit masking, tracking, keyframing, compositing, and typographic control. 

These approaches offer different trade-offs between automated reconstruction and fine-grained creator control. However, localized text repair presents a distinctive case in which the surrounding video may already be satisfactory and the corrupted textual region may still contain useful spatial or contextual evidence even when its rendered characters are unreliable. Our work focuses on this post-generation setting and examines how useful evidence from the generated artifact can be retained while unreliable properties are selectively revised.

\subsection{Interactive Control in Generative Media Authoring}

HCI research on computational and AI-assisted authoring has examined how automation can reduce low-level effort while preserving opportunities for human judgment and revision~\cite{shneiderman2007creativity,frich2019mapping}. ArtKrit~\cite{ma2025computational}, for example, provides computational support while retaining artist intervention, RealityCanvas~\cite{xia2023realitycanvas} combines user-authored spatial structures with automated animation, and VideoCraft~\cite{li2025videocraft} supports localized manipulation in generative video authoring. VideoDoodles~\cite{yu2023videodoodles} and TextAlive~\cite{kato2015textalive} extend editable authoring to scene-aware video overlays and kinetic typography, respectively. These systems demonstrate the value of exposing intermediate representations and localized controls rather than presenting generation as an entirely opaque transformation~\cite{huh2025videodiff,chung2023promptpaint,wang2024promptcharm}.

Related human--AI authoring systems have similarly explored decomposing complex computational processes into smaller, inspectable stages. AI Chains~\cite{wu2022aichains}, for instance, organizes language-model workflows into modular steps whose intermediate outputs can be examined and revised. Such approaches suggest that controllability can depend not only on whether users can edit a final output, but also on whether meaningful intermediate decisions are exposed for intervention~\cite{suh2024luminate,liu2022opal}.

Generative media editing creates a recurring tension between high-level automation and localized control~\cite{wang2024lave,tilekbay2024expressedit,rewriting2026video}. Prompt-based transformations make complex edits easy to invoke~\cite{hertz2022prompt,wang2023reprompt} but may provide limited leverage when only one aspect of the result is incorrect~\cite{zamfirescu2023why}. At generation time, SparseCtrl adds sparse structural controls to text-to-video models~\cite{guo2025sparsectrl}. Direct-manipulation tools offer finer-grained intervention~\cite{shneiderman1997direct,masson2024directgpt} but can require substantially more manual work. Existing reconstruction and generative-editing approaches often modify semantic, spatial, and visual properties together through a shared transformation, such as localized regeneration, propagation, or inpainting~\cite{zhou2023propainter,liu2024generative,wu2023tune}. Our work builds on this literature by examining localized repair as a workflow in which these aspects can be treated as separable points of intervention.

\subsection{Mixed-Initiative Interaction and Editable Automation}

Mixed-initiative interaction concerns how responsibility and initiative are distributed between users and computational systems~\cite{allen1999mixed,horvitz1999principles,rezwana2023cofi}. Rather than assigning a task entirely to either the user or the system, mixed-initiative interfaces allow computational assistance and human judgment to contribute at different stages of an interaction~\cite{oh2018ilead}.

Human--AI interaction research has further emphasized the importance of supporting users when automated outputs are uncertain or incorrect. Amershi et al.~\cite{amershi2019guidelines} highlight the need for AI systems to communicate their behavior and provide mechanisms for correction and recovery. Yang et al.~\cite{yang2020reexamining} similarly identify uncertainty in AI capabilities and outputs as a central challenge for interaction design. Related work also examines overreliance in AI-assisted decision-making~\cite{bansal2021team,bucinca2021trust} and expectation-setting for imperfect AI~\cite{kocielnik2019accept}. More broadly, human-centered approaches to machine learning argue for designing AI systems around situated human practices rather than treating automation as an isolated technical component~\cite{gillies2016humancentered}. In visual authoring, GenAssist supports blind and low-vision creators in inspecting and comparing generated images~\cite{huh2023genassist}. These issues are particularly relevant in creative repair because automated errors can differ in both consequence and recoverability. An incorrect semantic interpretation, a drifting spatial estimate, and a visually inconsistent reconstruction may all require different forms of intervention. Prior mixed-initiative work provides general principles for sharing control, but less attention has been given to how initiative should be distributed across multiple properties of the same generated artifact.

We build on this work by examining localized generative repair as a setting in which different repair decisions may warrant different levels and forms of automation. Rather than assuming a single appropriate level of human involvement, we investigate how computational assistance can reduce repetitive operations while keeping consequential repair decisions open to creator judgment.

\begin{table*}[t]
\centering
\small
\caption{Representative approaches to localized text correction in video and the forms of control they expose to creators.}
\label{tab:comparison}
\resizebox{\textwidth}{!}{%
\begin{tabular}{p{2.8cm}p{3.2cm}p{3.4cm}p{3.4cm}p{4.2cm}}
\toprule
\textbf{Approach} &
\textbf{Primary Intervention} &
\textbf{Spatial Handling} &
\textbf{Semantic Control} &
\textbf{Creator Intervention} \\
\midrule

AE / CapCut \cite{adobe2024aftereffects, wulan2024capcut} &
Manual compositing and text replacement &
Manual / assisted tracking and keyframing &
Direct text specification &
Fine-grained frame-, trajectory-, and appearance-level editing \\
\addlinespace

ProPainter \cite{zhou2023propainter} &
Video-region reconstruction &
Propagation from surrounding frames &
Not designed for recovering intended text &
Region and input configuration \\
\addlinespace

Re-prompting / V2V \cite{liu2024generative, pika2025} &
Generative revision &
Model-driven regeneration &
Prompt-based specification &
Iterative prompting or regeneration \\
\addlinespace

\textbf{\textit{GlyphFix}} &
Localized text repair &
Automatic association and trajectory stabilization &
Candidate-based inference with manual input &
Semantic confirmation and localized appearance editing \\
\bottomrule
\end{tabular}%
}
\end{table*}

\section{Formative Study}

We conducted a formative study to understand how video creators approached localized text repair in AI-generated videos using their existing editing and generative workflows. Rather than comparing particular tools, we aimed to identify recurring breakdowns and decision points in current repair practices. We focused on semantic specification, spatial continuity, repetitive repair operations, and visual integration. These observations informed the design requirements of \textit{GlyphFix}.

\subsection{Participants}

We recruited five video creators (P1--P5; three men and two women) spanning professional post-production and independent AI-assisted video creation. P1 was a visual-effects artist experienced with \textit{Adobe After Effects} (AE), including film VFX; P2 was a commercial video director; P3 and P4 regularly created and published AI-generated videos on social media; and P5 was an independent vlogger. Participants had an average of 4.2 years of relevant creative experience ($SD=1.3$). We intentionally recruited heterogeneous production practices to capture contrasting approaches to conventional and generative repair rather than represent the broader creator population.

\subsection{Materials and Procedure}

Each session lasted approximately 70 minutes. We first conducted a 25-minute semi-structured interview about participants' video-production practices, experiences with artifacts in AI-generated videos, and typical repair strategies. Participants then completed a 45-minute repair activity using familiar tools.

We prepared six AI-generated clips containing visibly corrupted textual elements, including relatively static scenes and clips with camera or object motion. Each participant selected two clips and replaced the corrupted text with a specified target string while producing a result they considered visually acceptable. Participants could use their usual workflows, including AE, \textit{CapCut}, and prompt-based generative editing or inpainting tools.

During the activity, we observed editing operations, repeated interventions, moments of difficulty, and criteria for judging repair quality. After each repair, participants explained their decisions, necessary operations, and encountered limitations. Because participants selected different clips and tools, the study was exploratory rather than comparative; we use the observations to identify recurring breakdowns and design-relevant decision points rather than compare individual editing systems.

\subsection{Analysis}

We analyzed interview transcripts together with observational notes from the repair activities. The analysis focused on episodes in which participants encountered breakdowns, changed strategies, repeated operations, or articulated criteria for acceptable repair. One researcher conducted an initial open-coding pass, after which the research team iteratively grouped related observations through discussion and affinity diagramming.

This process identified four recurring forms of breakdown concerning semantic specification, spatial continuity, repetitive operations, and visual integration. Given the small, heterogeneous sample, we do not claim thematic saturation or estimate the prevalence of particular behaviors; instead, we use these observations to motivate the interaction design of \textit{GlyphFix}.

\begin{figure*}[t]
  \centering
  \includegraphics[width=\linewidth]{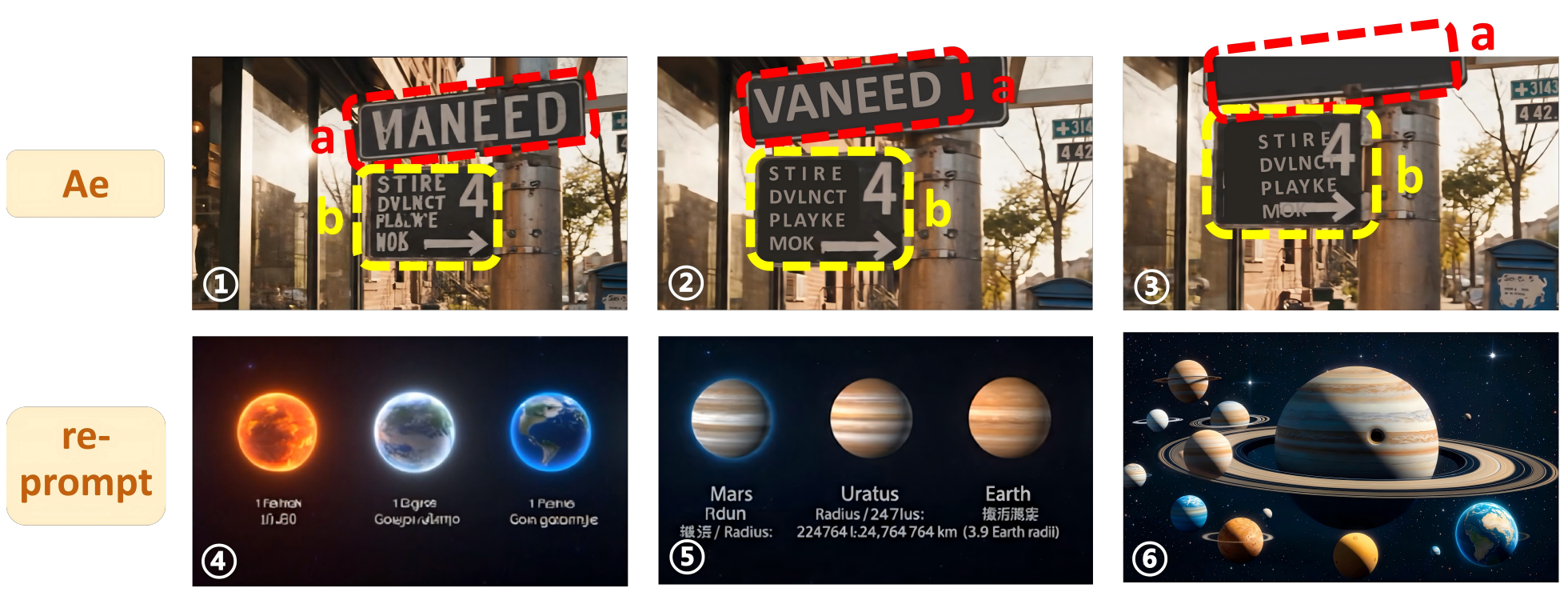}
  \caption{Representative breakdowns observed in localized text repair using conventional editing and generative re-editing. Top: an AE-based repair workflow.
  \textcircled{1} The source frame contains two corrupted text regions (a and b).
  \textcircled{2} Both regions are successfully reconstructed when source evidence and tracking remain stable.
  \textcircled{3} In a more challenging segment, region a disappears while the replacement for region b becomes spatially misaligned.
  Bottom: generative re-editing of a clip with corrupted textual labels.
  \textcircled{4} Source frame.
  \textcircled{5} Re-editing with Veo alters broader scene content while leaving textual errors unresolved.
  \textcircled{6} Re-editing with Seedance changes both scene composition and textual content.
  Together, these examples illustrate different failure modes: conventional workflows can require fragile cross-frame manipulation, whereas generative revision can introduce changes beyond the intended repair region.}
  \Description{Six video frames arranged in two rows compare breakdowns in conventional and generative text-repair workflows. The top row shows an After Effects workflow in which two corrupted text regions are successfully reconstructed under stable conditions but later exhibit disappearance and spatial misalignment. The bottom row shows a source frame with corrupted labels and two generatively re-edited results in which content outside the intended text-repair region is also changed.}
  \label{fig:workflow_failures}
\end{figure*}

\subsection{Findings}

Participants broadly relied on two forms of repair. P1 and P2 primarily used conventional VFX workflows involving masking, tracking, keyframing, and manual text replacement, whereas P3--P5 more often used prompt-based regeneration or localized generative editing. Across these workflows, we observed four recurring breakdowns concerning semantic correctness, spatial continuity, repetitive operations, and visual integration. Figure~\ref{fig:workflow_failures} shows representative examples.

\subsubsection{Semantic Correctness Remained a Commitment Rather Than a Generative Output}

Generative repair reduced some manual operations, but specifying the desired text did not guarantee that the result would preserve it. For example, P4 requested that a sign contain ``CAFE,'' yet the generated characters remained visually plausible while semantically incorrect. As P4 explained, ``It doesn't understand what I want to write at all; it's just blindly generating randomly.''

This episode highlights the distinction between visual plausibility and semantic correctness. Even when creators already knew what a repaired element should say, they still needed to verify whether the generative operation preserved that specification. Semantic content therefore remained something creators needed to inspect and confirm.

\subsubsection{Artifact Motion Was Useful Evidence, but Not Spatial Ground Truth}

Participants using conventional tracking encountered a different tension. Corrupted text still provided evidence about where a replacement should appear and how it moved with the scene, but the observed trajectory could also contain generation-induced instability. Following it too literally could transfer unwanted jitter or deformation into the repair.

P1 summarized this problem: ``Perfectly fitting a flawed, distorted trajectory only makes the newly added text look equally terrible.'' Participants therefore distinguished between preserving underlying scene motion and reproducing every frame-level fluctuation. The source trajectory was useful spatial evidence without necessarily serving as ground truth.

\subsubsection{Repair Was Fragmented Across Repetitive Iteration Loops}

The two workflow types imposed different forms of repetitive work. Conventional VFX workflows required repeated masking, tracking, keyframe adjustment, text placement, and inspection. Generative workflows reduced some frame-level manipulation but introduced repeated cycles of prompt revision, regeneration, waiting, and checking for unintended changes.

Across both approaches, localized repair remained fragmented across multiple iterations. Existing workflows offered either detailed low-level manipulation or repeated generative revision, but relatively few intermediate points where creators could intervene selectively without revisiting a larger portion of the repair process.

\subsubsection{Visual Integration Remained an Authoring Decision After Semantic Correction}

Participants also judged whether a repaired element visually belonged in the surrounding scene. A semantically correct and spatially stable replacement could still be unsatisfactory when its typography or treatment differed from the generated environment. For example, P2 disliked replacing a stylized sign with a plain typographic overlay and wanted the repaired element to retain characteristics of the surrounding visual style. Thus, inserting the correct characters did not complete the repair. Typography and visual integration remained authoring decisions after semantic content and placement had been established.

\subsection{Design Requirements}

We translated the four observed breakdowns into design requirements that specify where creator judgment should remain explicit and where automation can reduce repetitive work.

\textbf{DR1: Keep Semantic Commitment Explicit and Revisable}

Semantic interpretations should remain provisional until creator confirmation. \textit{GlyphFix} therefore presents inferred text as revisable proposals that creators can select, replace, or override directly.

\textbf{DR2: Treat Artifact Motion as Evidence Rather Than Ground Truth}

Corrupted trajectories may contain both meaningful scene motion and generation-induced instability. \textit{GlyphFix} therefore uses observed motion as evidence for spatial anchoring while suppressing transient jitter and deformation.

\textbf{DR3: Reduce Repetitive Operations While Preserving Consequential Decisions}

Routine cross-frame processing should be automated where possible, while decisions affecting semantic content or intended appearance remain visible to creators.

\textbf{DR4: Keep Visual Appearance Revisable After Semantic Correction}

Because semantic correctness does not ensure visual integration, appearance should remain independently revisable after the intended text has been established. These requirements organize repair around semantic content, spatial behavior, and visual appearance while using automation to reduce repetitive work without silently committing consequential decisions.

\section{Design and Workflow}
\label{sec:glyphfix}

\textit{GlyphFix} is an interactive system for localized repair of corrupted text in AI-generated videos. The design follows a central observation from the formative study: a corrupted textual element should not be treated as a single visual target to reconstruct faithfully. Its semantic content, spatial relationship to the scene, and visual appearance can provide different kinds of evidence and can fail independently. \textit{GlyphFix} therefore represents these properties separately and assigns automation and creator intervention differently across them.

\begin{figure*}[t]
    \centering
    \includegraphics[width=\linewidth]{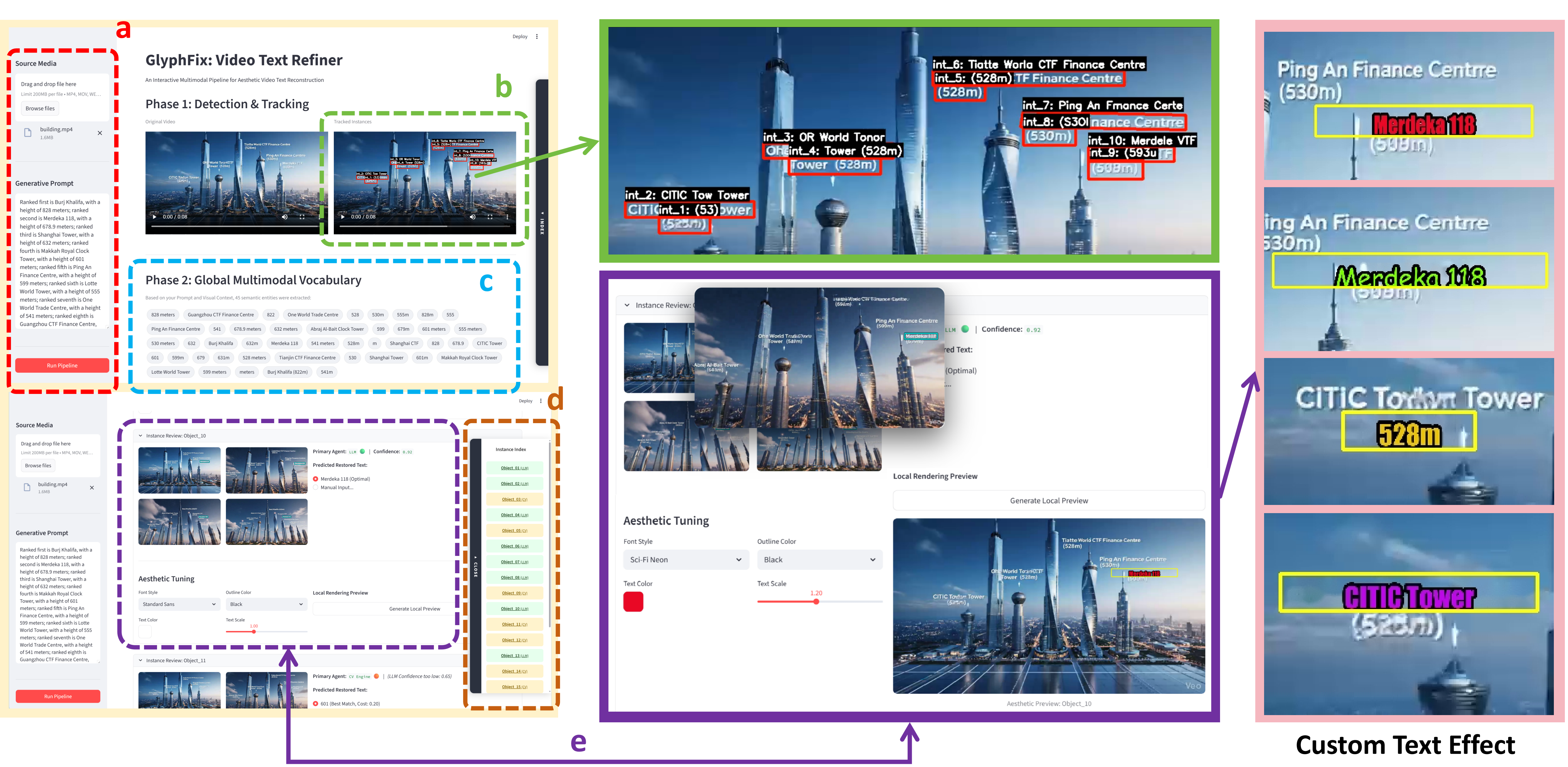}
    \caption{
    Interface and repair workflow of \textit{GlyphFix}.
    \textbf{(a) Input Module}: importing the source video and optional generation context;
    \textbf{(b) Localization Display}: inspecting detected textual regions;
    \textbf{(c) Candidate Pool}: reviewing proposed textual interpretations;
    \textbf{(d) Index Drawer}: navigating repair instances; and
    \textbf{(e) Editing Interface}: confirming textual content and adjusting replacement appearance.
    Across the workflow, \textit{GlyphFix} associates observations over time, aggregates evidence into semantic proposals, and renders creator-confirmed replacements along stabilized trajectories.
    }
    \Description{
    The GlyphFix interface is shown as a sequence of five components corresponding to video input, localization of corrupted text, candidate text suggestions, navigation among repair instances, and appearance editing. The workflow proceeds from detecting and associating textual observations to semantic confirmation, appearance revision, and stabilized rendering.
    }
    \label{fig:pipeline}
\end{figure*}

The workflow consists of four stages: (1) detecting textual observations and associating them across frames into \textit{repair instances}; (2) aggregating textual and contextual evidence to generate candidate semantic interpretations; (3) allowing creators to confirm or replace the intended text and revise its appearance; and (4) rendering the confirmed replacement along an automatically estimated and stabilized trajectory. Figure~\ref{fig:pipeline} summarizes the interface and workflow.

Rather than requiring continuous frame-by-frame intervention, \textit{GlyphFix} concentrates creator input at selected decision points. Semantic outputs remain provisional until explicitly confirmed, and appearance parameters remain editable before rendering. Spatial association and trajectory stabilization, by contrast, are primarily automated in the current prototype. This asymmetry is deliberate: the system reduces repetitive cross-frame manipulation, while the evaluation later reveals that consequential local spatial failures require stronger recovery mechanisms than the current implementation provides.

\begin{table}[t]
\centering
\caption{Division of labor across the three repair layers in the current \textit{GlyphFix} prototype.}
\label{tab:division_of_labor}
\small
\begin{tabular}{p{0.15\linewidth}p{0.36\linewidth}p{0.37\linewidth}}
\toprule
\textbf{Layer} & \textbf{System role} & \textbf{Creator intervention} \\
\midrule
Semantic &
Aggregates cross-frame OCR and contextual evidence; generates and ranks candidate interpretations &
Confirms a candidate, selects an alternative, or directly enters the intended text \\

Spatial &
Associates regions across frames; estimates and stabilizes trajectories &
Inspects the resulting placement through the repair workflow; direct trajectory editing is not exposed in the current prototype \\

Appearance &
Maintains appearance parameters separately from semantic content and provides contextual preview &
Adjusts typeface, color, and relative scale before rendering \\
\bottomrule
\end{tabular}
\end{table}

\subsection{Usage Scenario}

Figure~\ref{fig:pipeline} illustrates \textit{GlyphFix} through an AI-generated ``Global Tallest Buildings Ranking'' video containing distorted building names and height labels. After importing the video and optional generation prompt, \textit{GlyphFix} associates cross-frame text observations into repair instances. For each instance, the creator can confirm a proposed interpretation, select an alternative, or enter the intended text directly, then adjust its typeface, color, and scale. The confirmed replacement is rendered along an estimated and stabilized trajectory, shifting effort from repeated frame-level manipulation toward semantic confirmation and localized visual revision.

\subsection{Constructing and Navigating Repair Instances}

A corrupted textual element may change shape, fragment, or temporarily disappear across adjacent frames. \textit{GlyphFix} therefore does not treat a single frame as a complete representation of that element. Instead, it detects textual regions frame by frame and associates spatially corresponding observations over time. Each resulting \textit{repair instance} stores a sequence of spatial observations together with the textual evidence accumulated along the trajectory. When observations are temporarily unavailable, neighboring observations can be used to maintain continuity across short gaps. Following DR2, these observations are treated as evidence about the element's relationship to the scene rather than as coordinates that must be reproduced literally. This distinction allows the subsequent rendering stage to preserve broader scene motion without reproducing every short-term fluctuation of the corrupted artifact. Repair instances also serve as the primary navigation unit in the interface. When a video contains multiple corrupted textual elements, the index drawer provides an overview of the detected instances. Selecting an instance brings its localized region, semantic proposals, and editing controls into focus. Creators therefore navigate among repair decisions rather than repeatedly locating individual text regions across the timeline. The detection, association, and trajectory-estimation procedures are described in Section~\ref{sec:implementation}.

\subsection{Semantic Proposals as Revisable Commitments}

For each repair instance, \textit{GlyphFix} aggregates partial OCR observations across frames together with contextual information supplied by the creator, such as the original generation prompt when available. Because individual observations can be incomplete or inconsistent, the system uses accumulated evidence to generate and rank a set of plausible textual interpretations.

The interface deliberately separates \textit{system inference} from \textit{semantic commitment}. Candidate strings are presented as provisional interpretations of the available evidence rather than as automatically accepted corrections. The creator can confirm the highest-ranked proposal, select an alternative, or directly enter the intended text when the candidate set is insufficient.

This interaction implements DR1 by reducing the search space for semantic repair while preserving an explicit recovery path when automated inference is incorrect. It also illustrates how \textit{GlyphFix} uses mixed initiative selectively: automation proposes and prioritizes possible interpretations, but the semantic content rendered into the final video remains a creator-confirmed decision.

The candidate-generation, ranking, inspection-cue, and visual-fallback procedures are described in Section~\ref{sec:implementation}.

\subsection{Appearance Revision and Contextual Preview}

Confirming the intended text does not determine how the repaired element should appear. As observed in the formative study, a semantically correct and spatially stable replacement can still appear visually disconnected from the surrounding scene. \textit{GlyphFix} therefore represents appearance separately from semantic content and keeps it revisable before final rendering.

\subsubsection{Localized Appearance Controls}

For each repair instance, creators can adjust the replacement's typeface, color, and relative scale. These parameters are stored separately from the confirmed semantic content, allowing creators to revise how an element is represented without reopening the semantic decision.

This separation implements DR4 by distinguishing \textit{what} the repaired element should communicate from \textit{how} it should be visually represented. The current prototype intentionally exposes a bounded set of typographic controls rather than attempting full scene-aware reconstruction. Richer properties such as lighting, shadow, texture, reflection, and surface-dependent deformation are not directly modeled by the current interface; we return to this limitation in the user study and discussion.

\subsubsection{Contextual Preview}

To support visual judgment before full rendering, \textit{GlyphFix} provides a localized preview of the active replacement within its surrounding frame. The corrupted region is temporarily removed, and the confirmed text is composited at the corresponding spatial location using the current appearance settings.

The preview allows creators to inspect typeface, scale, color, and local visual integration without rendering the complete video. Creators can iteratively revise the exposed appearance parameters while viewing their effects in context. The preview is an authoring aid rather than a guarantee that the replacement will reproduce all scene-dependent visual properties of the source artifact.

The underlying removal, perspective transformation, and compositing procedures are described in Section~\ref{sec:implementation}.

\subsection{Automated Spatial Handling and Stabilized Rendering}

Spatial behavior is handled differently from semantic and appearance decisions in the current prototype. Once a repair instance has been constructed, \textit{GlyphFix} estimates its trajectory from cross-frame observations and applies temporal stabilization before compositing the creator-confirmed replacement.

The observed trajectory of generated text can contain both meaningful scene motion and frame-to-frame instability introduced by generation errors. Following DR2, \textit{GlyphFix} treats this trajectory as spatial evidence rather than literal ground truth. The renderer therefore suppresses short-term positional fluctuations while retaining larger changes associated with estimated scene motion. This follows the distinction identified in the formative study between \textit{following the scene} and \textit{following the artifact}: a repaired element should remain anchored to the moving scene without necessarily inheriting every deformation or jitter of the corrupted text.

This stage also exposes an important boundary of the current design. Unlike semantic content and appearance parameters, the estimated trajectory is not directly editable through a keyframe or path-editing interface. Creators benefit from reduced frame-level manipulation when the estimate is adequate, but local drift or association errors cannot yet be corrected through a lightweight trajectory-specific intervention. We treat this limitation as an empirical design finding rather than claiming that the current prototype fully realizes creator recoverability at the spatial layer.

The stabilization and rendering procedures are described in Section~\ref{sec:implementation}.

\subsection{Design Summary}

Taken together, \textit{GlyphFix} implements a \textit{property-specific mixed-initiative} workflow: semantic interpretations remain explicit and revisable, spatial processing is more strongly automated, and appearance remains creator-adjustable. This asymmetric division of labor reduces repetitive cross-frame operations while preserving intervention at consequential repair decisions. Section~\ref{sec:implementation} describes the corresponding implementation.

\section{Implementation}
\label{sec:implementation}

This section describes the computational procedures that support the \textit{GlyphFix} workflow. The current prototype uses a Streamlit frontend and a Python backend for video processing, text localization, semantic proposal generation, trajectory estimation, preview, and rendering. The implementation supports a workflow in which semantic proposals and appearance settings remain creator-revisable, while cross-frame spatial estimates are computed automatically and exposed through preview and rendering.

\subsection{System Setup}

Video decoding, image processing, geometric transformation, and perspective mapping are implemented using OpenCV~\cite{bradski2000opencv} and imageio. Pillow is used to rasterize anti-aliased text for preview and final compositing. Text regions are detected locally using EasyOCR with the CRAFT text detector~\cite{baek2019character}.

Semantic proposals are generated asynchronously through a cloud API using Kimi-K2.5. For each repair instance, the model receives accumulated OCR observations together with contextual information from the original generation prompt and returns candidate textual interpretations. These outputs are treated as proposals rather than final semantic decisions: the interface presents candidate interpretations for creator inspection and confirmation. We selected Kimi-K2.5 based on practical considerations including context-window support, instruction following, and response latency; we did not conduct a comparative evaluation of alternative language models.

On a workstation equipped with a single NVIDIA RTX 4070 SUPER GPU, processing a 10-second, 30-fps video required approximately 10 seconds for OCR and local feature extraction in our prototype. Cloud-based semantic inference typically required 20--30 seconds, depending on network and model-server latency, while final rendering and audio multiplexing required less than 30 seconds. These measurements describe the current prototype configuration rather than constitute a system-performance benchmark and may vary with video resolution, hardware, network conditions, and remote-service load.

\subsection{Text Localization and Repair-Instance Construction}

Scene-text detection and recognition face diverse appearance challenges~\cite{long2021scene}. Generated text may change shape, fragment, or become partially unreadable across adjacent frames, causing OCR to produce multiple detections for what visually corresponds to a single textual element. \textit{GlyphFix} therefore first consolidates nearby detections within each frame and subsequently associates them across frames.

For two detections $A$ and $B$ in the same frame, the system merges them when their height ratio is at most $1.5$, their vertical-center difference satisfies

\begin{equation}
|\Delta c_y| \leq 0.5\bar{h},
\end{equation}

and their horizontal gap satisfies

\begin{equation}
\Delta x \leq 1.5\bar{h},
\end{equation}

where $\bar{h}$ denotes the mean height of the two detections. The outermost vertices of the merged regions are then used to construct a new quadrilateral.

The system next associates regions across frames in a tracking-by-detection formulation~\cite{bewley2016simple} using spatial displacement, relative scale change, and local appearance. The assignment cost between an existing track $i$ and a detection $j$ is

\begin{equation}
C_{i,j}
=
\alpha D_{i,j}
+
\beta
\left(
R^{w}_{i,j}+R^{h}_{i,j}
\right)
+
\gamma
\left(
1-S^{fp}_{i,j}
\right),
\end{equation}

where $D_{i,j}$ is the Euclidean distance in pixels between the centers of the two regions. Relative width and height changes are computed symmetrically as

\begin{equation}
R^{w}_{i,j}
=
\frac{|w_i-w_j|}
{\max(w_i,w_j)},
\qquad
R^{h}_{i,j}
=
\frac{|h_i-h_j|}
{\max(h_i,h_j)},
\end{equation}

and $S^{fp}_{i,j}$ is the correlation between 32-bin grayscale histograms extracted from the two regions. Global assignment is solved using the Hungarian algorithm~\cite{kuhn1955hungarian}. We use $\alpha=0.1$, $\beta=10$, and $\gamma=50$ throughout the prototype.

When an observation is temporarily unavailable but detections exist on both sides of the missing interval, the system estimates the intermediate region position by interpolation between neighboring observations rather than immediately terminating the repair instance. This allows short periods of missed OCR detection to remain part of a continuous cross-frame track.

Each resulting track stores a sequence of spatial observations together with the OCR strings obtained over time. The track initializes a \textit{repair instance}, which serves as the interaction unit for semantic proposal generation, appearance editing, and final rendering.

\subsection{Semantic Proposal Generation and Ranking}

For each repair instance, \textit{GlyphFix} aggregates OCR observations across frames rather than relying on recognition from a single frame. Individual observations may be truncated, distorted, or temporarily unreadable while still providing complementary evidence across time. The accumulated OCR sequence and the original generation prompt are supplied to Kimi-K2.5 to generate a set of candidate textual interpretations. These candidates are subsequently ranked against the observed textual evidence before being presented to the creator.

For the text-based ranking path, each candidate is compared with the accumulated OCR observations using Gestalt Pattern Matching~\cite{ratcliff1988pattern}. Generated text is frequently truncated or partially occluded; therefore, an OCR observation that appears as a substring of a longer candidate would otherwise receive an unnecessarily low similarity score. When an observed OCR string is contained within a candidate, the prototype applies a similarity floor of $0.85$:

\begin{equation}
S_{\mathrm{text}}
=
\max
\left(
S_{\mathrm{Gestalt}},0.85
\right).
\end{equation}

The value $0.85$ is a ranking heuristic rather than a calibrated probability of semantic correctness. The resulting score determines the ordering of semantic proposals shown in the interface; it does not automatically determine the final textual content.

The ranking output is also mapped to a lightweight visual inspection cue. Instances are marked orange when the Top-1 similarity score falls below $\tau_{\mathrm{cue}}=0.8$ or when the visual fallback path is used, whereas predictions with scores of at least $0.8$ in the text-based path are marked green. This binary cue is intended to help allocate creator attention and should not be interpreted as a calibrated confidence estimate.

\subsubsection{Visual Fallback}

When the accumulated observations for a repair instance contain no usable non-empty OCR string, textual similarity cannot provide a meaningful ranking. In these cases, \textit{GlyphFix} routes the candidate set to a visual fallback that compares rendered candidate strings directly with the corrupted image region.

Each candidate string is rasterized into a reference image, and Sobel operators~\cite{sobel19683x3} are applied to both the rendered candidate and the corrupted target region to obtain gradient-magnitude maps:

\begin{equation}
G =
\sqrt{G_x^2 + G_y^2},
\end{equation}

where $G_x$ and $G_y$ denote the horizontal and vertical gradient components.

After normalization, normalized cross-correlation (NCC)~\cite{lewis1995fast} provides an appearance-similarity term $A$. Because candidates whose proportions differ substantially from the observed region can otherwise obtain misleading local matches, the system additionally computes an aspect-ratio compatibility term:

\begin{equation}
R_c =
\frac{
\min
\left(
w_{\mathrm{word}},w_{\mathrm{target}}
\right)}
{
\max
\left(
w_{\mathrm{word}},w_{\mathrm{target}}
\right)
}.
\end{equation}

The visual matching cost is then

\begin{equation}
C_{\mathrm{cv}}
=
1-
\left(
A\cdot R_c^{1.5}
\right).
\end{equation}

Candidates are ranked in ascending order of $C_{\mathrm{cv}}$, and the highest-ranked alternatives are presented to the creator. As in the text-based path, visual similarity is used to order semantic proposals rather than to commit the final repair automatically.

\begin{figure}[t]
    \centering
    \includegraphics[width=\linewidth]{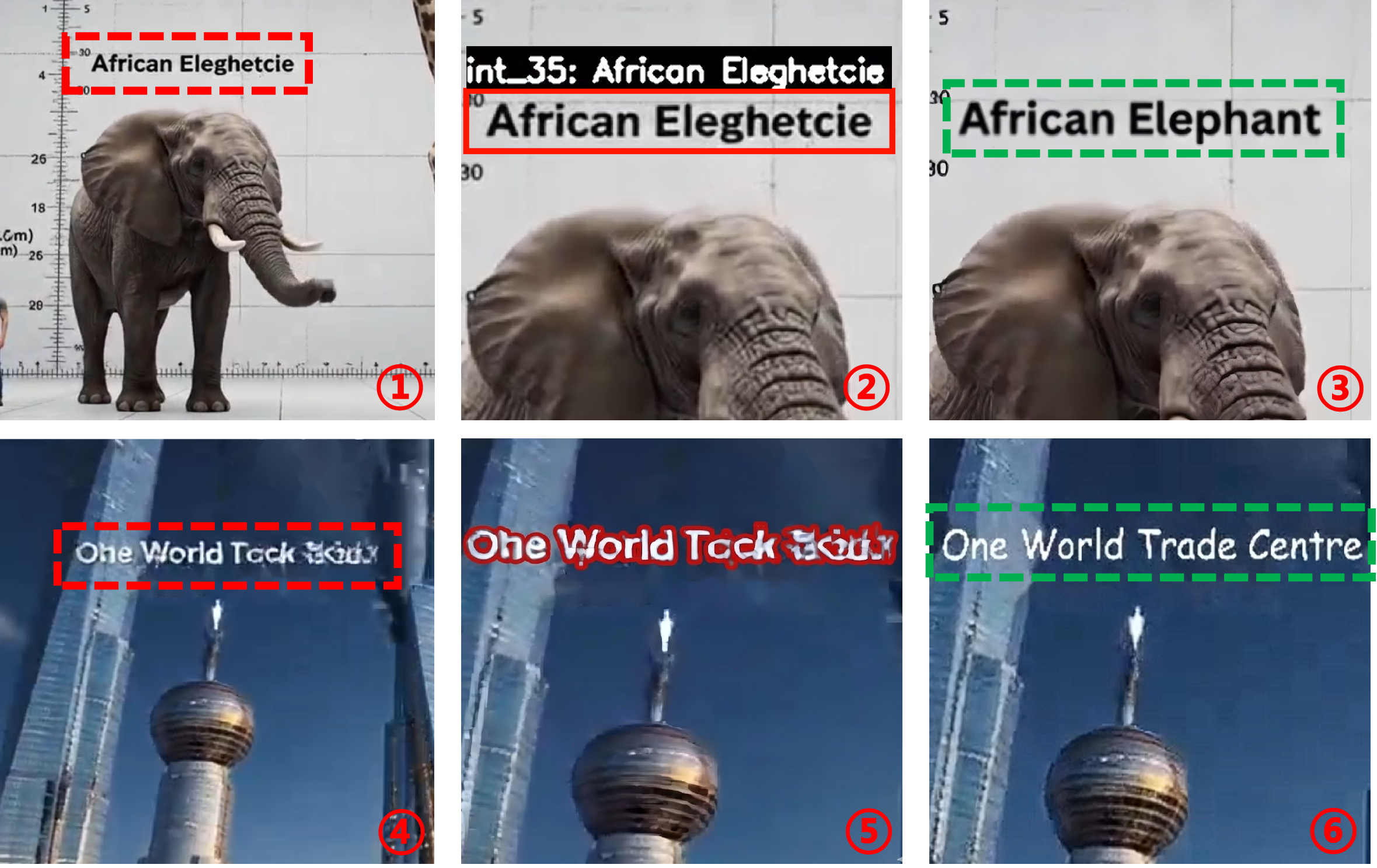}
    \caption{
    Semantic proposal generation and ranking in \textit{GlyphFix}.
    Candidate interpretations are generated from accumulated OCR observations and contextual information.
    When usable OCR evidence is available, the text-based path ranks candidates against the accumulated observations.
    When no usable OCR string is available, the visual fallback compares rendered candidates with the corrupted region using gradient-based normalized cross-correlation and aspect-ratio compatibility.
    Both paths produce ranked proposals for creator confirmation rather than automatically committing a repair.
    }
    \Description{
    A diagram of the two candidate-ranking paths in GlyphFix. Candidate text interpretations are generated using accumulated OCR observations and contextual information. Instances with usable textual evidence are ranked through text similarity, while instances without usable OCR strings are routed to a visual comparison between rendered candidate text and the corrupted video region. Both paths produce ranked candidate suggestions for creator confirmation.
    }
    \label{fig:cascaded_matching}
\end{figure}

\subsection{Trajectory Stabilization}

Tracks derived from corrupted textual observations can contain high-frequency fluctuations caused by unstable generated glyphs and detection noise. Related work addresses camera-motion stabilization~\cite{matsushita2006full,grundmann2011auto} and temporal consistency of processed video frames~\cite{lai2018learning}. Following DR2, \textit{GlyphFix} treats these observations as spatial evidence rather than coordinates that must be reproduced literally. The estimated trajectories are therefore stabilized before the creator-confirmed replacement is rendered.

Polygon vertices are first smoothed using a sliding-window average with a window size of two frames. The prototype then applies a dead-zone temporal filter to the vertical coordinate. Let $y'_t$ denote the estimated vertical coordinate at frame $t$, and let $y_{t-1}$ denote the previously rendered coordinate. Their frame-to-frame displacement is

\begin{equation}
\Delta y =
|y'_t-y_{t-1}|.
\end{equation}

When the displacement exceeds the threshold $\tau$, the rendered coordinate is updated using an exponentially weighted moving-average step~\cite{hunter1986exponentially}:

\begin{equation}
y_t =
y_{t-1}
+
\lambda
\left(
y'_t-y_{t-1}
\right),
\end{equation}

where $\tau=1.5$ pixels in the processed frame and $\lambda=0.8$. For smaller displacements, the previous coordinate is retained:

\begin{equation}
y_t = y_{t-1}.
\end{equation}

These parameters were selected empirically during prototype development and held fixed throughout the evaluation. The filter suppresses small frame-to-frame fluctuations while allowing larger changes in the estimated trajectory to propagate to the rendered replacement. This procedure operationalizes the distinction identified in the formative study between following broader scene motion and reproducing short-term instability in the corrupted artifact.

\subsection{Overlap Handling}

When multiple repaired text instances are simultaneously visible, their reconstructed regions can occasionally overlap after trajectory stabilization. Avoiding label overlap is also a concern in information visualization~\cite{luboschik2008particle}. As a lightweight rendering heuristic, \textit{GlyphFix} checks active bounding boxes pairwise before compositing each frame.

For two regions with positive horizontal and vertical overlap, the vertical displacement applied to each region is

\begin{equation}
d_{\mathrm{push}}
=
\frac{\mathrm{overlap}_y}{2}
+
0.1\bar{h},
\end{equation}

where $\mathrm{overlap}_y$ denotes the vertical overlap and $\bar{h}$ is the mean height of the two regions. The additional $0.1\bar{h}$ term provides a separation margin equal to $10\%$ of their mean height. The upper region is displaced upward and the lower region downward by $d_{\mathrm{push}}$. Pairwise resolution is applied iteratively for up to three iterations per frame.

This procedure is intended only to reduce direct label collisions during rendering. It does not modify the creator-confirmed textual content or stored appearance parameters. The current prototype also does not expose these automatically introduced spatial offsets for direct creator editing.

\subsection{Preview, Rendering, and Export}

For localized preview, \textit{GlyphFix} first removes the estimated corrupted region using the Telea inpainting algorithm~\cite{telea2004image}. The creator-confirmed replacement string is rasterized as an anti-aliased RGBA texture and mapped to the corresponding video region using a perspective transformation~\cite{hartley2003multiple}. The preview enables creators to inspect typeface, color, scale, and local visual integration without rendering the complete video.

During final rendering, the confirmed text and appearance parameters are composited along the stabilized trajectory. The resulting frames are encoded and multiplexed with the original audio track. Semantic selections, trajectory estimates, and appearance parameters are maintained as separate state variables within each repair instance. This separation allows creators to revise semantic or appearance settings without rerunning the entire repair pipeline, while previously computed cross-frame spatial information can be reused.

\section{Technical Characterization}
\label{sec:technical_validation}

We conducted an offline evaluation to characterize the operating range and failure modes of the automated components used by \textit{GlyphFix}. The purpose of this evaluation was not to establish state-of-the-art recognition or tracking performance, but to assess whether the intermediate outputs produced by the current prototype were sufficiently reliable to function as proposals within the mixed-initiative repair workflow.

\subsection{Evaluation Set and Measures}

The evaluation used 32 AI-generated video clips, each 10 seconds long, containing 417 target text instances in total. The clips were generated using four video-generation models: Kling 3.0 Omni, Seedance 2.0, Runway Gen-3, and Pika 2.1. The evaluation set included relatively static textual elements as well as cases involving camera or object motion, perspective change, partial occlusion, and varying levels of textual corruption.

For each target text instance, we recorded the intended text and manually annotated its spatial region on frames sampled at uniform temporal intervals throughout the visible duration of the instance. The same temporal sampling strategy was applied across clips, providing annotations distributed over each trajectory rather than concentrating annotations around visually salient or difficult moments.

The evaluation examined three parts of the automated pipeline.

\textbf{Semantic proposals.}
We measured whether the intended text appeared as the highest-ranked candidate (Top-1 accuracy), appeared among the first three candidates (Top-3 recall), or was absent from the generated candidate set.

\textbf{Cross-frame association.}
We compared estimated regions with the temporally sampled manual annotations using region intersection-over-union (IoU) and normalized center error. For each annotated frame, center error was computed as the Euclidean distance between the centers of the estimated and annotated regions, normalized by the diagonal length of the annotated region. Errors were first averaged within each target instance and then across instances. Track fragmentation was recorded when observations belonging to a single target textual element were represented by multiple estimated tracks rather than one continuous association.

\textbf{Trajectory stabilization.}
We evaluated stabilization using trajectory variation and motion deviation. For a trajectory with region centers $\mathbf{c}_1,\ldots,\mathbf{c}_T$, trajectory variation was defined as the mean frame-to-frame Euclidean displacement:

\begin{equation}
V =
\frac{1}{T-1}
\sum_{t=2}^{T}
\left\|
\mathbf{c}_t-\mathbf{c}_{t-1}
\right\|_2.
\end{equation}

We computed $V$ before and after stabilization and report the relative reduction in trajectory variation. Motion deviation measured the mean Euclidean distance between the stabilized region center $\hat{\mathbf{c}}_t$ and the corresponding manually annotated center $\mathbf{c}^{*}_t$ on annotated frames:

\begin{equation}
E_{\mathrm{motion}}
=
\frac{1}{K}
\sum_{t \in \mathcal{A}}
\left\|
\hat{\mathbf{c}}_t-\mathbf{c}^{*}_t
\right\|_2,
\end{equation}

where $\mathcal{A}$ is the set of annotated frames and $K=|\mathcal{A}|$. Motion deviation is reported in pixels. Together, these measures characterize the trade-off between suppressing short-term fluctuation and preserving broader scene motion.

\begin{table}[t]
\centering
\caption{Technical characterization of the automated components in \textit{GlyphFix}.}
\label{tab:technical_validation}
\small
\begin{tabular*}{\columnwidth}{@{\hspace{2em}\extracolsep{\fill}}lc@{\extracolsep{0pt}\hspace{2em}}}
\toprule
\textbf{Metric} & \textbf{Result} \\
\midrule
Semantic Top-1 accuracy & 94.5\% \\
Semantic Top-3 recall & 97.6\% \\
Candidate miss rate & 2.4\% \\
Region IoU & 0.78 \\
Normalized center error & 0.04 \\
Track fragmentation rate & 10.4\% \\
Trajectory-variation reduction & 68.5\% \\
Motion deviation & 1.2 px \\
\bottomrule
\end{tabular*}
\end{table}

\subsection{Results}

Table~\ref{tab:technical_validation} summarizes the aggregate performance of the automated components across the evaluation set.

Across the 417 target text instances, the intended text was the highest-ranked semantic proposal in 94.5\% of cases and appeared within the Top-3 candidates in 97.6\%. The intended text was absent from the generated candidate set in 2.4\% of instances.

For cross-frame association, the estimated text regions achieved a mean region IoU of 0.78 and a normalized center error of 0.04. The track fragmentation rate was 10.4\%. Association failures were most apparent during rapid camera motion and brief partial occlusions, where text detections became intermittent or spatially ambiguous.

Across target instances, trajectory stabilization reduced short-term trajectory variation by 68.5\%, while the stabilized trajectories showed a mean motion deviation of 1.2 px from the temporally sampled manual annotations.

These results characterize the behavior of the current prototype on the studied evaluation set rather than establish general-purpose recognition, association, or tracking performance. In particular, the results help motivate the mixed-initiative design of \textit{GlyphFix}: semantic candidates remain subject to creator confirmation, while spatial failures under difficult motion and occlusion conditions indicate the need for stronger local correction mechanisms in future systems.

\section{User Study}
\label{sec:user_study}

\subsection{Study Design}

We conducted a within-subject study with two workflow conditions: a participant-selected conventional editing workflow and \textit{GlyphFix}. Under each workflow, participants completed one simple and one complex repair task. For corresponding tasks, the source video and intended replacement text were held constant across conditions. Condition order was counterbalanced: eight participants completed the conventional workflow first and eight completed \textit{GlyphFix} first. The presentation order of the simple and complex tasks was also counterbalanced. Because participants encountered the same repair requirements under both workflows, this design improves direct comparability but may introduce familiarity or carry-over effects.

\subsection{Participants}

We recruited 16 participants through social media with varying levels of video-editing experience. Participants were aged 19--29 years ($M=22.6$, $SD=2.1$) and reported an average of 3.1 years of video-editing experience ($SD=1.9$). Their experience ranged from novice creators with under one year of editing experience to experienced editors with over five years: 2 participants had $<1$ year, 7 had 1--3 years, 4 had 3--5 years, and 3 had $>5$ years of experience. Eight participants had professional experience in video production or post-production, while the remaining eight had less experience with professional editing software but prior experience with consumer-oriented or generative-AI video tools.

For the conventional condition, nine participants used \textit{Adobe After Effects} (AE) and seven used \textit{CapCut}, based on their prior familiarity. We analyze these together as a single \textit{conventional workflow} condition because the study was designed to compare \textit{GlyphFix} with participants' familiar editing practices rather than to compare AE and CapCut as separate experimental conditions. All participants provided informed consent before the study.

\subsection{Tasks and Procedure}

All evaluated clips were 10 seconds long at $1920 \times 1080$ resolution and 30 fps. We defined two task-complexity levels based on the number of corrupted text instances and the difficulty of their spatial behavior. \textit{Simple tasks} contained 1--2 instances with primarily planar motion, relatively static backgrounds, and minimal perspective deformation. \textit{Complex tasks} contained 3--5 instances and involved conditions such as dynamic 3D camera motion, foreground occlusion, strong perspective change, or severe glyph distortion. These categories were defined independently of completion time.

Each participant completed one simple and one complex repair under each workflow, yielding four trials. Corresponding tasks used the same source video and intended replacement text across conditions. In the conventional condition, participants used their selected editor to remove corrupted text, establish its cross-frame placement, insert the specified replacement, and adjust its appearance using operations such as masking, tracking, keyframing, and compositing. In the \textit{GlyphFix} condition, participants reviewed detected repair instances, confirmed or manually entered the replacement text, adjusted available appearance parameters, and rendered it along the estimated and stabilized trajectory.

Because the intended replacement text was provided in both conditions, the study evaluates execution of creator-known repairs rather than independent semantic recovery; semantic-recovery performance is evaluated separately in Section~\ref{sec:technical_validation}.

Each session began with a study introduction and brief \textit{GlyphFix} familiarization, followed by the four repair trials, which required approximately 150 minutes in total on average. We recorded completion time, observed difficulties, repeated operations, and manual interventions. Completion time was measured from task onset until the participant indicated that the repair was ready for completion or export. Participants completed a post-task questionnaire after each condition and a semi-structured interview after both conditions covering effort, automated suggestions, perceived control, visual reconstruction, workflow preference, and system limitations. The complete protocol appears in Appendix~\ref{app:interview_protocol}.

\subsection{Measures and Analysis}

\textbf{Quantitative Measures and Statistical Testing.}
We collected task-completion time and seven subjective post-task ratings. The questionnaire assessed \textit{Mental Demand}, \textit{Temporal Demand}, \textit{Frustration}, \textit{Creativity}, \textit{Efficiency}, \textit{Visual Satisfaction}, and \textit{Ease of Use} using 7-point Likert scales (1 = ``Very Low'' / ``Strongly Disagree'', 7 = ``Very High'' / ``Strongly Agree''). Lower ratings indicated a more favorable experience for Mental Demand, Temporal Demand, and Frustration, whereas higher ratings were favorable for the remaining items. We treat these measures as individual exploratory items rather than as aggregated or validated construct scores. Our primary inferential comparison examined task-completion time between the two workflow conditions using paired within-participant data. The Shapiro--Wilk test did not indicate a departure from normality in the paired differences ($W=0.94$, $p=.36$). We therefore used a two-tailed paired-samples $t$-test to compare completion time between the conventional workflow and \textit{GlyphFix}. In addition to the test statistic, we report the standardized paired-samples effect size as Cohen's $d_z=t/\sqrt{N}$~\cite{lakens2013effect}. Completion times for the simple and complex tasks are reported descriptively to characterize how the workflow difference appeared across the two pre-defined task-complexity levels. We do not use these task-specific descriptive values to make an inferential claim about a workflow-by-complexity interaction. Post-task questionnaire responses are likewise presented descriptively using the mean and standard deviation ($M$, $SD$) for each item.

\paragraph{Independent Output-Quality Assessment.}
To complement participants' self-determined judgments of task completion, we conducted a separate independent assessment of the resulting repair quality. Five independent raters with prior video-editing or visual-effects experience evaluated the repair material without being informed of the workflow used to produce it. The raters were not involved in the formative study, system development, or main user study. Each rater assessed five dimensions on seven-point scales, where 1 indicated the poorest evaluation and 7 indicated the strongest evaluation: \textit{Semantic Correctness}, referring to whether the repaired text communicated the intended textual content; \textit{Spatial Alignment}, referring to whether the replacement remained appropriately positioned relative to the surrounding scene; \textit{Temporal Stability}, referring to whether the replacement remained visually stable over time without distracting jitter or fluctuation; \textit{Visual Integration}, referring to how naturally the repaired element blended with the surrounding visual appearance; and \textit{Overall Repair Quality}, referring to the overall perceived quality of the repair. Raters additionally answered a binary question asking whether the repair was acceptable for practical use. Because the assessment yielded one aggregate set of ratings from each rater rather than repeated ratings of multiple independently identifiable repair targets, we analyze these judgments descriptively using the mean and standard deviation for each dimension and report the proportion of raters who considered the repair acceptable for practical use.

\textbf{Qualitative Data Collection and Analysis.}
Semi-structured post-study interviews were audio-recorded and transcribed verbatim. Two researchers reviewed the interview transcripts together with observational session notes and screen recordings. We used a codebook-based thematic analysis to identify recurring patterns concerning cognitive effort, mixed-initiative agency, visual reconstruction, and workflow boundaries. The two researchers first independently open-coded four transcripts and compared their interpretations to develop an initial shared codebook. They then independently applied the codebook to the remaining transcripts while iteratively refining category definitions and theme boundaries as new observations emerged. Differences in interpretation were discussed between the researchers and resolved through consensus~\cite{mcdonald2019reliability}. The resulting themes were used to explain how participants experienced the division of labor between automation and manual intervention rather than to estimate the prevalence of particular attitudes in a broader population of video creators.

\section{Results}

We report results from task-completion time, post-task ratings, observations, and semi-structured interviews. Quantitative measures characterize differences in operational effort and participants' subjective experience across the two studied workflows, while the qualitative findings help explain how participants experienced automation, control, visual reconstruction, and the limitations of the current prototype.

\begin{table}[t]
\centering
\caption{Post-task ratings for the participant-selected conventional workflow and \textit{GlyphFix} ($N=16$). Values are mean (SD) on 7-point scales. The conventional condition includes participants using AE ($n=9$) and CapCut ($n=7$). Down arrows indicate measures for which lower values are more favorable; up arrows indicate measures for which higher values are more favorable.}
\label{tab:user_ratings}
\small
\begin{tabular*}{\columnwidth}{@{\hspace{0.8em}\extracolsep{\fill}}lcc@{\extracolsep{0pt}\hspace{0.8em}}}
\toprule
\textbf{Measure} & \textbf{Conventional} & \textbf{\textit{GlyphFix}} \\
\midrule
Mental Demand $\downarrow$     & 5.56 (0.89) & 3.63 (1.20) \\
Temporal Demand $\downarrow$   & 5.31 (1.25) & 3.19 (1.38) \\
Frustration $\downarrow$       & 4.81 (1.05) & 3.31 (1.25) \\
Efficiency $\uparrow$          & 2.38 (1.15) & 5.81 (1.17) \\
Ease of Use $\uparrow$         & 2.50 (1.15) & 5.69 (1.08) \\
Creativity $\uparrow$          & 5.31 (0.87) & 4.94 (1.00) \\
Visual Satisfaction $\uparrow$ & 6.06 (0.93) & 5.63 (0.96) \\
\bottomrule
\end{tabular*}
\end{table}

\begin{table}[t]
\centering
\caption{Independent output-quality ratings for the evaluated \textit{GlyphFix} repair material ($N=5$ raters). Ratings were provided on 7-point scales, where higher values indicate more favorable evaluations. Values are mean (SD).}
\label{tab:independent_quality}
\small
\begin{tabular*}{\columnwidth}{@{\hspace{2em}\extracolsep{\fill}}lc@{\extracolsep{0pt}\hspace{2em}}}
\toprule
\textbf{Measure} & \textbf{Rating} \\
\midrule
Semantic Correctness & 6.00 (0.71) \\
Spatial Alignment & 4.40 (1.14) \\
Temporal Stability & 4.60 (0.55) \\
Visual Integration & 4.00 (0.71) \\
Overall Repair Quality & 4.60 (1.14) \\
\bottomrule
\end{tabular*}

\vspace{3pt}
\parbox{\columnwidth}{\footnotesize Practical-use acceptability: 4 of 5 raters (80\%) judged the repair acceptable for practical use.}
\end{table}

\subsection{Repair Time and Post-task Ratings}

Participants completed the studied repairs substantially faster with \textit{GlyphFix} than with their participant-selected conventional workflows. For the simpler repairs, conventional editing required 30--50 minutes ($M=38.2$), compared with 10--20 minutes using \textit{GlyphFix} ($M=13.8$). For the more complex repairs, the corresponding times were 70--90 minutes ($M=79.5$) and 10--20 minutes ($M=18.2$), respectively. These task-specific values are descriptive and illustrate how completion time differed across the two task-complexity levels.

Across all studied repairs, mean completion time was 58.9 minutes for the conventional workflow and 16.0 minutes for GlyphFix. Thus, GlyphFix required approximately 27.2\% of the mean completion time of the conventional workflows, corresponding to a 72.8\% reduction in mean completion time. A paired-samples $t$-test indicated a significant within-participant difference, $t(15) = 11.2$, $p < .001$, corresponding to a paired-samples effect size of $d_z = 2.80.$ These results characterize the difference between the two studied workflows as a whole. They should not be interpreted as a pure computational speedup because the conventional editors exposed a broader range of trajectory, compositing, and appearance-refinement operations than the current GlyphFix prototype.

Post-task ratings showed corresponding descriptive differences in participants' experience (Table~\ref{tab:user_ratings}). \textit{GlyphFix} received lower ratings for Mental Demand, Temporal Demand, and Frustration, and higher ratings for Efficiency and Ease of Use. Creativity was descriptively slightly lower with \textit{GlyphFix} ($M=4.94$) than with the conventional workflow ($M=5.31$), as was Visual Satisfaction ($M=5.63$ vs.\ $M=6.06$). Thus, the reduction in repair time and operational effort was not accompanied by uniformly more favorable ratings across all aspects of the authoring experience.

Interview and observational data help explain this pattern. Participants described conventional repair as requiring sustained attention to masking, tracking, and keyframe alignment. P3 characterized these repeated operations as the ``dirtiest and most tiring'' part of the workflow, while P4 similarly emphasized the cumulative effort involved in masking, tracking, feathering, and reconstructing corrupted regions. These accounts suggest that reducing repetitive frame-level manipulation contributed importantly to the observed difference in completion time, while the descriptive Creativity and Visual Satisfaction ratings also indicate that reduced operational effort did not eliminate participants' desire for richer authoring control.

\subsection{Independent Output-Quality Assessment}
\label{sec:independent_quality_results}

The independent assessment provided a complementary view of repair quality beyond participants' self-determined completion judgments. As shown in Table~\ref{tab:independent_quality}, \textit{Semantic Correctness} received the highest rating ($M=6.00$, $SD=0.71$). \textit{Temporal Stability} was rated $M=4.60$ ($SD=0.55$), while \textit{Spatial Alignment} received $M=4.40$ ($SD=1.14$). \textit{Overall Repair Quality} was also rated $M=4.60$ ($SD=1.14$).

\textit{Visual Integration} received the lowest rating among the five dimensions ($M=4.00$, $SD=0.71$). This pattern suggests that the evaluated repair was strongest in preserving the intended semantic content, while richer integration with the visual properties of the surrounding scene remained more limited. This distinction is consistent with the scope of the current renderer, which supports typeface, color, scale, and perspective-transformed placement but does not reconstruct richer scene-dependent properties such as illumination, reflections, texture, or depth-dependent appearance. Four of the five independent raters (80\%) judged the evaluated repair acceptable for practical use. Taken together, the ratings provide evidence that the large reduction in operational repair time did not simply result in obviously unusable output: the evaluated repair retained high semantic correctness and was regarded as practically acceptable by most raters. At the same time, the comparatively lower Visual Integration rating identifies a remaining boundary of the current prototype rather than supporting a claim of output-quality equivalence with conventional editing.

\subsection{Qualitative Findings}

The interviews further clarified how participants experienced the division of labor in \textit{GlyphFix}. Three recurring themes concerned how automation redistributed creator control, the distinction between temporal stability and visual integration, and the forms of intervention that remained unsupported by the current prototype.

\subsubsection{Automation Redistributed Rather Than Removed Creator Control}

Participants did not describe control as a single property of the workflow. Instead, their accounts distinguished among semantic, spatial, and aesthetic decisions, with different expectations for automation at each layer.

At the semantic level, participants generally valued candidate suggestions when they remained revisable. P3 compared the workflow to an assistant preparing a draft while leaving final approval to the creator, and P7 similarly emphasized that recommendations did not substantially reduce control because ``the final decision is still mine.'' Manual entry was particularly important for uncommon terms, brand names, or cases in which the candidate set was incorrect or incomplete. Participants also used system cues to allocate attention selectively. P5 described rapidly reviewing suggestions marked in green while examining orange-coded suggestions more carefully. At the same time, participants did not all prefer the same degree of oversight: P8 suggested an optional one-click mode for cases in which users did not want to inspect individual candidates. Proposal-based interaction was therefore valued not simply as a fixed human-in-the-loop requirement, but as a way of preserving different possible levels of creator involvement.

At the spatial level, automated tracking reduced repetitive keyframe work, but participants wanted stronger intervention mechanisms when a trajectory failed locally. P7 proposed a Bezier-like trajectory editor that would allow a small segment of an otherwise acceptable track to be corrected, while P13 reported drift and lost associations during rapid motion and occlusion. Aesthetic control was similarly bounded: participants appreciated adjustments to typeface, color, and scale, but P11 wanted finer parameters such as letter spacing, line spacing, and character proportions.

Together, these accounts suggest that \textit{GlyphFix} did not simply increase or decrease creator control. Rather, automation redistributed where control was exercised: semantic commitment remained explicitly revisable, routine spatial processing became more automated, and appearance editing remained creator-facing but was constrained by the parameters exposed by the prototype.

\subsubsection{Stability and Visual Integration Were Distinct Goals}

Participants often described generation-induced deformation and temporal instability as properties they would not want to preserve in ordinary repair contexts. P5 argued that generation-induced deformation did not need to be preserved, while P6 considered stable text more appropriate for conventional commercial use. For these participants, reproducing corrupted glyph shapes or unstable trajectories was not a desirable form of fidelity.

However, temporal stability did not guarantee convincing visual integration. P4 described clean replacement text as appearing ``pasted'' onto the scene when it failed to reflect environmental lighting, shadows, glow, or other visual effects. P7 similarly noted missing lighting, grain, and reflections, while P11 requested controls for blur, edge treatment, and custom typography. P14 further emphasized depth, curved surfaces, and occlusion as important for more convincing scene integration.

Not all participants regarded the original distortion as undesirable. P12 noted that malformed text could sometimes intentionally contribute to the recognizable aesthetic of AI-generated video. Participants therefore distinguished between removing unwanted instability and determining how the repaired element should visually relate to its context.

This distinction is consistent with the descriptive questionnaire results: the large differences in Efficiency and Ease of Use were not accompanied by corresponding advantages in Creativity or Visual Satisfaction. The current prototype therefore supports a bounded form of appearance editing rather than full reconstruction of scene-dependent visual style. The independent output-quality assessment reinforces this distinction: Temporal Stability received a mean rating of 4.60 ($SD=0.55$), whereas Visual Integration received the lowest mean rating among the five assessed dimensions ($M=4.00$, $SD=0.71$). Together, the qualitative and independent-rating results suggest that temporal stabilization and scene-aware visual integration should be treated as related but distinct repair goals.

\subsubsection{Remaining Limitations Pointed to More Local and Scene-aware Intervention}

Participants identified limitations across semantic, spatial, and visual aspects of repair. Semantic candidates could remain incorrect or omit the intended term, particularly for domain-specific terminology, brand names, or heavily corrupted regions. As P3 noted, ``for client commercials with custom brand names, the model often hallucinated plausible common words; having an immediate manual override was essential to prevent being locked into incorrect suggestions.'' Manual input provided a recovery path, but these cases reinforced the role of candidate generation as provisional assistance rather than autonomous semantic correction.

Spatial failures were most apparent under rapid motion, brief occlusions, strong perspective change, and non-rigid deformation. Participants wanted more robust interpolation and, importantly, mechanisms for correcting only the problematic portion of an otherwise usable trajectory without re-executing localization globally. P13 observed that ``when a foreground subject walked past a sign, the bounding box drifted; I wanted to anchor a single keyframe and let the system interpolate the gap, rather than resetting the track.''

Visual limitations reflected the prototype's bounded typographic renderer. Beyond parametric font adjustments, participants frequently requested richer scene-aware visual treatments. P9 emphasized the need for an open import pipeline: ``commercial workflows rely on bespoke brand typography and vector assets; allowing users to import external transparent PNGs or SVG glyphs directly onto the tracked layer would broaden practical utility immensely.'' P11 expressed a similar need. Participants also identified workflow friction when navigating long linear lists of repair instances in videos containing denser text. P10 and P16 suggested more direct canvas-based interaction in which selecting or drawing a region on the video viewport would immediately surface the corresponding editing controls.

Finally, participants suggested several possible applications beyond garbled-text correction, including cross-lingual video localization, advertising-copy iteration, subtitle cleanup, and repair of other malformed generated elements such as logos or distorted body parts. These suggestions should be understood as prospective extensions rather than capabilities evaluated in the present study. They nevertheless point toward a broader design space for localized re-authoring in which semantic, spatial, and visual properties can be revised without regenerating an entire otherwise usable video.

\section{Discussion}

Our findings suggest that localized repair of AI-generated video involves more than improving recognition, tracking, or rendering accuracy. GlyphFix required only 27.2\% of the mean completion time of participant-selected conventional workflows. Independent raters reported high Semantic Correctness ($M=6.00$), with Temporal Stability and Overall Repair Quality both averaging $4.60/7$; four of five raters considered the repair acceptable for practical use. However, Visual Integration received the lowest rating ($M=4.00$), consistent with the lack of corresponding advantages in Creativity and Visual Satisfaction. These results suggest that GlyphFix reduced repetitive operational work without uniformly improving all output properties. They further support two implications for mixed-initiative generative authoring: creator control can be property-specific rather than scalar, and different properties of a generated artifact can have unequal evidential value for repair.

\subsection{Creator Control Is Property-Specific, Not Scalar}

The reduction in repair time appears to stem largely from replacing repetitive frame-level operations such as masking, tracking, keyframe adjustment, and repeated inspection. Automation therefore changed \textit{where} effort was spent rather than eliminating creator judgment. Semantic commitment remained explicitly revisable, spatial processing became more automated, and appearance remained creator-facing but bounded by the controls exposed by the prototype.

This distribution complicates a scalar view of control as simply ``more manual'' or ``more automated.'' Participants were generally willing to delegate routine spatial processing when it worked, but wanted local intervention when trajectories failed; they accepted semantic proposals when they remained easy to inspect and override; and they requested richer control when visual integration became an authoring concern. The relevant design question is therefore not only \emph{how much control should the user have?}, but \emph{over which properties, at which moments, and with what recovery mechanism?}~\cite{louie2020novice,chung2022talebrush}.
The three layers are not supported by identical forms of evidence in our evaluation. Semantic proposal quality was characterized technically, while the user study supplied the intended replacement text and therefore did not behaviorally isolate independent semantic recovery. The user study instead shows how revisable semantic commitment operated within a creator-known repair alongside automated spatial processing and creator-facing appearance revision.

The questionnaire results are consistent with this interpretation. Mental Demand, Temporal Demand, Frustration, Efficiency, and Ease of Use descriptively favored GlyphFix, whereas Creativity and Visual Satisfaction did not. The independent ratings add a complementary output-side perspective: semantic correctness remained strong and most raters regarded the repair as practically acceptable, but visual integration remained comparatively limited. Reducing operational work therefore did not remove the need for authorial judgment; instead, it shifted that judgment toward properties for which participants considered their intervention consequential.
\subsection{Aesthetic Decoupling: Generated Properties Have Unequal Evidential Status}

Participants also did not treat every visible property of a generated artifact as equally worth preserving. Approximate placement and broader scene motion could remain useful evidence for where repaired text belonged, while high-frequency jitter, malformed glyph shapes, and unstable contours were treated as generation failures. Similarly, scene-dependent properties such as lighting, texture, reflection, and depth could remain valuable for visual integration even when the textual element itself required replacement.

We describe this distinction as \textit{aesthetic decoupling}. Aesthetic decoupling is not merely localized editing or the separation of an artifact into editable layers. It concerns cases in which observable properties of the same generated artifact have \emph{unequal evidential status}: some properties remain useful evidence of creator intent, scene structure, or visual context, whereas others are consequences of generation failure and should not be treated as reconstruction targets. Repair therefore requires deciding not only \emph{where} to edit, but also \emph{which properties of the source remain trustworthy enough to preserve}.

This perspective reframes fidelity in post-generation authoring. Fidelity to creator intent need not imply fidelity to every visible property of a generated output. A repaired element may appropriately preserve scene motion while suppressing trajectory jitter, retain contextual appearance while replacing malformed glyphs, or reuse spatial structure while revising semantic content. Interfaces for generative repair should therefore make explicit which properties are preserved, stabilized, recomputed, or returned to creator judgment.

\subsection{Design Implications for Mixed-Initiative Generative Repair}

\subsubsection{DI1: Place Automation Boundaries According to Error Consequence and Recoverability}

Automation boundaries should depend not only on whether an operation is repetitive or technically automatable, but also on the consequence of an error and how easily the creator can recover from it. Automatic tracking reduced repeated keyframe work, yet local trajectory failures remained visually consequential and were difficult to correct in the current prototype. Semantic inference showed a complementary pattern: imperfect proposals remained useful because creators could inspect alternatives or directly enter the intended text.

This suggests \textit{consequence- and recoverability-sensitive automation}. Stronger automation is appropriate when errors remain visible and inexpensive to repair; consequential errors require explicit and localized recovery mechanisms~\cite{amershi2019guidelines,kulesza2015debugging}. For generative repair, these mechanisms may include semantic override, segment-level reassociation, local trajectory editing, reversible appearance changes, and bounded recomputation rather than restarting an entire repair process.

\subsubsection{DI2: Match Recovery Mechanisms to the Property That Is Uncertain}

Different forms of uncertainty require different forms of intervention. Semantic ambiguity can be addressed through alternative candidates or direct text entry; spatial uncertainty may require highlighting problematic intervals or allowing local trajectory correction; and visual mismatch calls for contextual preview and richer appearance controls. A generic confidence score or global ``regenerate'' action does not provide the same recoverability.

Future mixed-initiative systems should therefore expose uncertainty together with a property-specific recovery path. Uncertainty becomes useful as an interaction resource when it tells creators \emph{what} may be wrong, \emph{where} intervention is needed, and \emph{what action} can repair the problem~\cite{lim2009demand,lim2009explainable}. The current \textit{GlyphFix} prototype only partially realizes this principle: semantic errors have a direct override path, while spatial failures remain substantially less correctable.

\subsubsection{DI3: Expose What Is Being Preserved and What Is Being Re-authored}

Aesthetic decoupling also suggests that repair interfaces should expose preservation decisions rather than treating the source artifact as a uniform target. For example, a system might preserve estimated scene motion while stabilizing short-term fluctuations, retain contextual appearance cues while replacing malformed text, or allow creators to choose whether a property should be copied, stabilized, regenerated, or manually revised.

Such controls need not expose every low-level parameter. Instead, they should make consequential preservation boundaries legible to creators. This can help distinguish intentional fidelity from accidental inheritance of generation artifacts and provide a clearer basis for negotiating automation in post-generation authoring.

\subsection{Limitations and Future Work}
\label{sec:limitations}

Several limitations bound our conclusions. First, rapid motion, strong deformation, long occlusions, or disappearing text can still produce drifting or fragmented trajectories, and \textit{GlyphFix} currently provides no direct trajectory editor. Joint point tracking~\cite{karaev2023cotracker} could also be investigated for trajectory estimation. Future systems should support correction of selected trajectory segments, associations, or occlusion intervals without global recomputation.

Second, the current renderer provides perspective-transformed 2D typography with typeface, color, and scale controls but does not reconstruct scene-dependent properties such as illumination, material appearance, curved surfaces, complex depth relationships, or occlusion. Future work could combine semantic confirmation with indoor illumination estimation~\cite{gardner2017learning}, geometry-aware reconstruction, or localized generative reconstruction while preserving an inspectable repair scope.

Third, semantic proposals remain fallible for heavily corrupted text, uncommon names, and domain-specific terminology and partly depend on contextual information such as the original generation prompt and external language model. Manual entry provides a recovery path, but future work should examine proposal quality when such context is unavailable or unreliable and across alternative models.

Finally, the user study involved 16 participants and a bounded set of localized text-repair tasks. Participant-selected AE or CapCut workflows served as ecologically grounded references rather than a standardized baseline, and conventional editors exposed substantially richer compositing, trajectory, and styling controls than GlyphFix. We complemented participants' self-determined completion judgments with an independent assessment by five raters. This assessment found high semantic correctness, generally positive temporal-stability and overall-quality ratings, and practical-use acceptability from four of five raters. However, the assessment was small and yielded one aggregate set of ratings per rater rather than repeated condition-level judgments over a larger corpus of matched GlyphFix and conventional outputs. It therefore provides an independent check on the usability of the evaluated repair but does not establish statistical equivalence between GlyphFix and conventional output quality. In particular, Visual Integration remained the lowest-rated dimension, consistent with the prototype's bounded appearance controls.

The intended replacement text was provided in advance in both workflow conditions, so the user study evaluates execution of a creator-known repair rather than independent semantic recovery. Semantic proposal accuracy is therefore supported by the technical characterization rather than behaviorally isolated in the user study. Future work should evaluate larger sets of matched outputs with repeated blinded ratings, examine broader creator populations and production settings, and study semantic recovery when the intended replacement is not supplied. For broader authoring tasks, future evaluations could use the Creativity Support Index.

\section{Conclusion}

We presented \textit{GlyphFix}, a mixed-initiative workflow for localized text repair in AI-generated video that separates semantic content, spatial behavior, and visual appearance. The system automates repetitive cross-frame processing while keeping semantic commitment and appearance revision creator-facing. Participants completed the studied repairs substantially faster with \textit{GlyphFix}; post-task ratings descriptively favored it for Mental Demand, Temporal Demand, Frustration, Efficiency, and Ease of Use, while Creativity and Visual Satisfaction did not show the same pattern.

Our findings suggest that post-generation repair benefits from property-specific allocation of automation and creator intervention. Automation boundaries should reflect the consequences and recoverability of errors, while fidelity to creator intent may require selectively preserving useful generated evidence and re-authoring unstable properties. We characterize the latter strategy as \textit{aesthetic decoupling}. Together, these perspectives frame localized repair as a negotiation among generated evidence, computational assistance, and creator judgment.

\bibliographystyle{ACM-Reference-Format}
\bibliography{CHI-27}

\appendix

\section{Post-study Interview Protocol}
\label{app:interview_protocol}

After participants completed both editing conditions, we conducted a semi-structured interview using the following guiding questions. Follow-up questions were asked when clarification or elaboration was needed.

\begin{enumerate}
    \item Looking back at the two tools you just used, which workflow did you prefer overall, and why?

    \item Which workflow felt more effortful or demanding to use? Which specific operations contributed most to this effort?

    \item \textit{GlyphFix} provides candidate text suggestions and automatically estimates spatial trajectories. How well did these automated components match your expectations? When did you feel the need to intervene or correct them manually, and how did this affect your sense of control?

    \item How did you perceive the trade-off between stabilizing the textual elements versus retaining the original, potentially distorted motion and appearance of the generated artifact? Which outcome do you generally prefer, and are there scenarios where preserving the artifact's raw characteristics is desirable?

    \item If \textit{GlyphFix} were available in your production workflow, what types of videos or repair tasks would you be most likely to use it for?

    \item Compared with conventional editing tools, what aspects of \textit{GlyphFix} worked well, and what specific capabilities or interaction controls would you want to add or improve?
\end{enumerate}

\end{document}